\documentclass[letterpaper, 10 pt, conference]{ieeeconf}  %

\IEEEoverridecommandlockouts                              %

\usepackage{amsmath}
\usepackage{amssymb}
\usepackage{graphicx}
\usepackage{algorithm}
\usepackage{algorithmic}

\usepackage[amsmath,thmmarks]{ntheorem}

\theoremstyle{plain}
\theoremheaderfont{\normalfont\bfseries}
\theorembodyfont{\normalfont}
\theoremseparator{.}
\theoremsymbol{\ensuremath{\square}}

\newtheorem{lemma}{Lemma}
\newtheorem{theorem}{Theorem}
\newtheorem{problem}{Problem}
\newtheorem{corollary}{Corollary}
\newtheorem{remark}{Remark}

\title{\LARGE \bf
Sampled-Data-Based Characterization of Lyapunov Inequalities for Stability Analysis
}

\author{Kewei Winston Liu$^{1}$, Ikumi Banno$^{2}$, Riku Funada$^{2}$, Shun-ichi Azuma$^{2}$%
\thanks{*This work was supported by the JSPS KAKENHI Grant Number JP25K17627.}%
\thanks{$^{1}$Kewei Winston Liu is with the Department of Mechanical Engineering, University of Washington, Seattle, WA 98195, USA.        {\tt\small kwliu03@uw.edu}}%
\thanks{$^{2}$Ikumi Banno, Riku Funada, and Shun-ichi Azuma are with Graduate School of Informatics, Kyoto University,
        Yoshida-honmachi, Sakyo-ku, Kyoto 606-8501, Japan.}
}

\begin{document}

\maketitle
\thispagestyle{empty}
\pagestyle{empty}

\begin{abstract}

Lyapunov inequalities are fundamental tools for stability analysis of continuous-time linear systems, but their direct use requires explicit system matrices. Hence, analysis via Lyapunov inequalities is not applicable when a mathematical model is unavailable. This paper addresses the problem of constructing the Lyapunov inequality only by sample data on a system, not by a system matrix, where only finitely many sampled states collected from state trajectories are available. We derive a data-driven matrix inequality that is a necessary condition for the original model-based Lyapunov inequality which is expressed entirely in terms of sampled data. We further apply the characterization to a feasibility-based test for the stability degree of an unknown system. Numerical examples show that the proposed test recovers a tight lower bound of the spectral abscissa only from sampled trajectories, even if the system model is unavailable.

\end{abstract}

\section{INTRODUCTION}

Matrix equations and inequalities are fundamental tools in modern systems analysis and control. Lyapunov equations and inequalities are used for stability analysis, stability degree evaluation, and computations of controllability and observability Gramians~\cite{c1,c5,c6}. Similarly, Riccati equations are central to optimal control~\cite{c6}. Furthermore, Sylvester equations appear in pole assignment, observer design, and coordinate transformations~\cite{c18}. Broadly speaking, linear matrix inequalities provide a unified convex framework for robust control, dissipativity analysis, and performance optimization~\cite{c1,c2,c4}. These tools are powerful because many qualitative and quantitative properties of dynamical systems can be reduced to algebraic conditions on matrices. However, most classical formulations are model-based and require explicit knowledge of the system matrices.

In contrast, behavioral approaches~\cite{c7,c14,c15,c24} have recently been presented as a direct data-driven framework, where measured trajectories are used as a representation of the system behavior itself. In this viewpoint, data are not merely used to estimate a state-space model. By contrast, they serve as an alternative description of the model class, enabling analysis and control directly from a dataset. As the mathematical foundation of this framework, Willems' fundamental lemma provides a behavioral representation of linear systems form persistently exciting data~\cite{c14} and has enabled data-driven formulation of stabilization, optimal control, and performance analysis~\cite{c15}. This direct viewpoint has subsequently led to a growing body of data-based formulations of matrix equations and inequalities.

To date, data-driven approaches for system-theoretic matrix equations have been actively developed, particularly for Lyapunov equations~\cite{c16,c17}, and Sylvester equations~\cite{c20,c21}. These approaches aim to construct matrix equations that are equivalent to the original model-based equations only from state trajectory data. However, data-driven characterization of matrix inequalities remains an open problem. In particular, unlike matrix equations, matrix inequalities inherently describe non-unique solution sets, which makes their data-based characterization fundamentally more challenging.

Motivated by this background, this paper investigates a data-driven characterization problem for Lyapunov inequalities. We focus on continuous-time linear systems where the available data consist of sampled state trajectories. As a solution to the problem, we derive a sampled-data-based matrix inequality that provides a necessary condition for the original model-based Lyapunov inequality. The proposed condition is expressed directly in terms of data matrices and does not require explicit identification of the state matrix. As an application, we use the resulting characterization to obtain sampled-data-based stability analysis of continuous-time systems. This method can provide a lower bound of a stability degree, defined by the spectral abscissa of the state matrix of the system. A notable feature of the proposed stability analysis is that it relies solely on sampled data, and does not require either continuous-time state trajectories or time-derivative measurements, unlike most existing approaches (e.g.,~\cite{c16,c17,c20,c21}). This feature is particularly important in practical scenarios, where only discrete-time measurements are typically available and derivative estimation is highly sensitive to noise.\\
\textbf{Notation:} Let $\mathbb{R}$, $\mathbb{R}^n$, and $\mathbb{R}^{n \times m}$ denote the set of real numbers, the $n$-dimensional Euclidean space, and the set of real $n \times m$ matrices, respectively. The set of $n \times n$ real symmetric matrices is denoted by $\mathbb{S}^n$, and the set of complex numbers are denoted by $\mathbb{C}$. For a matrix $A, A^\top$ denotes its transpose, and $\mathrm{rank}(A)$ denotes its rank. The identity matrix of size $n$ is denoted by $I_n$. For $P \in \mathbb{S}^n$, the notation $P \succ 0 (P \prec 0)$ means that $P$ is positive definite (negative definite). For a complex number $\lambda \in \mathbb{C}$, $\mathrm{Re}(\lambda)$ denotes its real part. \\
\textbf{Mathematical Facts:} 
The following elementary facts~\cite{c23} will be used in this paper:
\begin{enumerate}
\renewcommand{\labelenumi}{\Roman{enumi})}
    \item Let $A\in \mathbb{S}^n$ and $S\in\mathbb{R}^{n\times m}$. If $A\prec 0$ and $\mathrm{rank}(S)=m$, then $S^\top A S\prec0$.
    \item Let $A \in \mathbb{S}^n$ and $S\in \mathbb{R}^{n\times m}$, if $S^\top A S\prec 0$ and $\mathrm{rank}(S) =n$, then $m=n$ and $A\prec 0$.
    \item Let $A,B\in \mathbb{R}^{n\times n}$. If $AB=BA$, then $e^{A+B} = e^A e^B$.
\end{enumerate}

\section{Problem Formulation}

\subsection{Lyapunov Inequality and Stability}

Consider the continuous-time linear autonomous system
\begin{equation}
    \label{auto_sys}
    \dot{x}(t) = A x(t),
\end{equation}
where $x(t) \in \mathbb{R}^n$ is the state and $A \in \mathbb{R}^{n \times n}$ is a constant matrix. Lyapunov inequality associated with this system is
\begin{equation}
    \label{standard_lyap_ineq}
    A^\top P + PA \prec 0,
\end{equation}
where $P \in \mathbb{S}^n$ is the unknown matrix. The following fact~\cite{c1,c5,c6} is useful for stability analysis of the system (\ref{auto_sys}).

\begin{lemma}
    \label{L1}
    Consider the system (\ref{auto_sys}) and the Lyapunov inequality (\ref{standard_lyap_ineq}). There exists a positive definite matrix $P \succ 0$ satisfying the Lyapunov inequality (\ref{standard_lyap_ineq}) if and only if the system (\ref{auto_sys}) is Hurwitz stable.
\end{lemma}

In addition to the standard Lyapunov inequality (\ref{standard_lyap_ineq}), we consider a shifted Lyapunov inequality to evaluate the stability degree of the system. As a quantitative measure of stability, we consider the spectral abscissa of the state matrix $A$, defined by
\begin{equation}
    \alpha(A):= \max_{i \in \{1,2,...,n\}} \mathrm{Re}(\lambda_i),
\end{equation}
where $\lambda_i \in \mathbb{C}$ denotes an eigenvalue of $A$. The quantity $\alpha(A)$ measures how far the poles of the system lie in the open left half-plane and therefore provides a natural indicator of the stability degree. 
We consider the shifted Lyapunov inequality
\begin{equation}
    \label{delta_lyap_ineq}
    (A+\Delta)^\top P+P(A+\Delta) \prec 0
\end{equation}
where the matrix $\Delta \in \mathbb{R}^{n \times n}$ is a given matrix. To evaluate the stability of the system (\ref{auto_sys}), we set $\Delta = \mu I_n$ and use $\mu \in \mathbb{R}$ to evaluate the stability degree of the system~\cite{c1,c5,c6}.

\begin{lemma}
    \label{L2}
    For given $\mu \in \mathbb{R}$, consider the Lyapunov inequality 
    \begin{equation}
        \label{mu_lyap_ineq}
        (A+\mu I_n)^\top P +P(A+\mu I_n) \prec 0.
    \end{equation}
    There exists a positive definite matrix $P\succ 0$ satisfying (\ref{mu_lyap_ineq})
    if and only if
    \begin{equation}
        \alpha(A)<-\mu.
    \end{equation}
\end{lemma}

These two results show that Lyapunov inequalities provide a natural basis not only for stability certification, but also for evaluating the stability degree of the system.

\subsection{Data-Driven Characterization Problem}

We now formulate the data-driven problem considered in this paper. The objective is to analyze the system (\ref{auto_sys}) through the Lyapunov inequality (\ref{delta_lyap_ineq}) when the state matrix $A$ is unknown. In such a case, the classical model-based inequality cannot be constructed directly, and stability-related analysis is therefore no longer available in its standard form. If one can derive a data-driven version of Lyapunov inequality directly from measured trajectories, then the system can be analyzed without explicitly identifying the model. A problem of deriving such an inequality is formalized as follows.

First, we define a state-trajectory dataset. Let $x(t,x_0)$ denote the solution of the system (\ref{auto_sys}) with the initial condition $x(0)=x_0$. We assume that available data are given by the sampled state-trajectory data on $q$ state trajectories $x(t,x_{i0}) \quad(t=0,kT,...,N_i T; i=1,2,...,q)$, where $q \in \mathbb{N}$ is the number of trajectories, $T > 0$ is the sampling period, and $x_{0i} \in \mathbb{R}^n$ is the initial state of the $i$-th trajectory, and $N_i \in \mathbb{N}$ is the number of the sampling steps of the i-th trajectory $(i=1,2,...,q)$. More precisely, the dataset is formalized by
\begin{equation}
    \label{st_dataset}
    \mathcal{D} = \bigcup_{i=1}^q \bigcup_{k=0}^{N_i} \Bigg\{\bigg(i,kT,x(kT,x_{0i})\bigg)\Bigg\}.
\end{equation}
For the dataset in (\ref{st_dataset}), we consider the following problem.

\begin{problem}
    \label{P1}
    For the system (\ref{auto_sys}), suppose that the matrix $A$ is unknown but the dataset as in (\ref{st_dataset}) is available. Let the matrix $\Delta \in \mathbb{R}^{n \times n}$ be given. Then, find a proposition $F_\mathcal{D} (P)$ such that
    \begin{equation}
        \label{problem_1}
        (A+\Delta)^\top P +P(A+\Delta) \prec 0 \Leftrightarrow F_\mathcal{D} (P)
    \end{equation}
    holds for all $P \in \mathbb{S}_n$.
\end{problem}

We give two remarks for Problem 1. First, a solution to Problem \ref{P1} enables direct analysis of unknown continuous-time systems from sampled state-trajectory data. Second, Problem 1 considers the case where the data are collected from the autonomous systems (\ref{auto_sys}); however, this restriction can be relaxed into the input-driven system
\begin{equation}
    \dot{x}(t)=Ax(t) + Bu(t),
\end{equation}
where $B\in \mathbb{R}^{n\times n}$ is a matrix. In fact, if impulse-like inputs are applied, the resulting state trajectories can be organized in the form of the dataset $\mathcal{D}$.

This paper focuses on deriving a necessary condition of the form
\begin{equation}
\label{rightproblem}
    (A+\Delta)^\top P+P(A+\Delta) \prec 0 \Rightarrow F_{\mathcal{D}}(P),
\end{equation}
rather than an equivalent condition as in (\ref{problem_1}). This choice is motivated by the inherent difficulty of obtaining an equivalent characterization from sampled data, since sampling inevitably leads to a loss of information on the continuous-time dynamics.

\section{Data-Driven Characterization of Lyapunov Inequalities}
\subsection{Main Result}

To derive a solution to Problem 1, we first organize the sampled state-trajectory data into a matrix form. Based on the dataset $\mathcal{D}$ in (\ref{st_dataset}), we define the matrices
\begin{equation}
    \label{initial_data_matrix}
    X_0 := [X_{01} \quad X_{02} \quad ... \quad X_{0q}] \in \mathbb{R}^{n \times N},
\end{equation}
\begin{equation}
    \label{final_data_matrix}
    X_1 := [X_{11} \quad X_{12} \quad ... \quad X_{1q}] \in \mathbb{R}^{n \times N},
\end{equation}
where
\begin{equation}
    N := \sum^{q}_{i=1} N_i
\end{equation}
and the block matrices $X_{0i} \in \mathbb{R}^{n \times N_i}$ and $X_{1i} \in \mathbb{R}^{n \times N_i} \hspace{1.5mm} (i=1,2,...,q)$ are defined by
\begin{equation}
    X_{0i} = [x_{0i} \quad x(T,x_{0i}) \quad ... \quad x((N_i - 1)T, x_{0i})]
\end{equation}
and
\begin{equation}
    X_{1i} = [x(T,x_{0i}) \quad x(2T,x_{0i}) \quad ... \quad x(N_i T, x_{0i})].
\end{equation}

By construction, both $X_0$ and $X_1$ are determined only from the sampled state-trajectory dataset $\mathcal{D}$. These matrices will serve as the basic data objects in the development of characterization.

Based on the data matrices $X_0$ and $X_1$, we now present the main characterization result. The following theorem gives a data-driven necessary condition (\ref{delta_lyap_ineq}) for the model-based Lyapunov inequality.

\begin{theorem}
    \label{main_result}
    Consider Problem \ref{P1} and suppose that
    \begin{enumerate}
        \item $A \Delta = \Delta A$ and
        \item $\mathrm{rank}(X_0) = n.$
    \end{enumerate}
    Let $G\in \mathbb{R}^{N\times n}$ be a matrix such that the square matrix $X_0G$ is nonsingular. Define the proposition $F_\mathcal{D}(P)$ by
    \begin{equation}
        \label{ddmain_result}
        G^\top(X_1^\top e^{\Delta^\top T} P e^{\Delta T}X_1 - X_0^\top P X_0)G \prec 0.
    \end{equation}
Then, the implication (\ref{rightproblem}) holds for all $P\in \mathbb{S}_n$.
\end{theorem}

\begin{proof}
    Notice that the matrix $G$ always exists under condition 2). As a preliminary to the proof, we show that
    \begin{equation}
        \label{discrete_lyap_ineq}
        e^{(A+\Delta)^\top T}Pe^{(A+\Delta)T} - P \prec 0.
    \end{equation}
    holds under (\ref{delta_lyap_ineq}). From (\ref{delta_lyap_ineq}), there exists a positive definite matrix $Q \in \mathbb{S}^n$ such that
    \begin{equation}
        \label{Lyap_eq}
        (A+\Delta)^\top P + P (A+\Delta) = -Q.
    \end{equation}
    Multiplying this equality from the left by $e^{(A+\Delta)^\top t}$ and from the right by $e^{(A+\Delta)t}$,  and integrating both sides over $[0,T]$, we obtain
    \begin{align}
        &\int^{T}_{0} e^{(A+\Delta)^\top t} \big((A+\Delta)^\top P +P(A+\Delta) \big)e^{(A+\Delta)t} \, dt 
        \nonumber \\
        &= - \int^{T}_{0} e^{(A+\Delta)^\top t}Qe^{(A+\Delta)t} \, dt.
    \end{align}
    For the left-hand side, we have
    \begin{align}
        &\int_{0}^{T} e^{(A+\Delta)^\top t} \big((A+\Delta)^\top P+P(A+\Delta) \big)e^{(A+\Delta)t} \, dt \nonumber\\
        &=\int^{T}_{0} \frac{d}{dt}\big(e^{(A+\Delta)^\top t}Pe^{(A+\Delta)t} \big) \, dt 
        \nonumber \\
        &= e^{(A+\Delta)^\top T}Pe^{(A+\Delta)T}-P.
    \end{align}
    Moreover, since $Q \succ 0$ and $T>0$, the matrix
    \begin{equation}
        \int^{T}_{0} e^{(A+\Delta)^\top t}Qe^{(A+\Delta)t} \, dt
    \end{equation}
    is positive definite \cite{c23}. Therefore, the inequality (\ref{discrete_lyap_ineq}) holds.

    Based on this fact, we show Theorem \ref{main_result}. Let $P \in \mathbb{S}^n$ and assume (\ref{delta_lyap_ineq}). Then, we have (\ref{discrete_lyap_ineq}) and thus
    \begin{equation}
    \label{Z0ePZ0}
        (X_0G) ^\top \big(e^{(A+\Delta)^\top T}Pe^{(A+\Delta)T}-P \big)(X_0G) \prec 0
    \end{equation}
    Under condition 1), it follows from Mathematical Fact III) that
    \begin{equation}
        e^{(A+\Delta)T} = e^{\Delta T} e^{AT}.
    \end{equation}
    from Mathematical Fact I), the left hand side of (\ref{Z0ePZ0}) can be transformed as follow.
    \begin{align}
    \label{align_1}
        &(X_0G) ^\top \big(e^{(A+\Delta)^\top T}Pe^{(A+\Delta)T}-P \big)(X_0G)
        \nonumber \\
        &=(X_0G)^\top \big(e^{A^\top T} e^{\Delta^\top T}Pe^{\Delta T}e^{AT}-P \big)(X_0G)
        \nonumber \\
        &=G^\top(e^{AT}X_0)^\top e^{\Delta^\top T}Pe^{\Delta T}(e^{AT}X_0)G-G^\top X_0^\top P X_0G.
    \end{align}
    By the definitions of $X_0$ and $X_1$, we have
    \begin{equation}
    \label{X1eATX0}
        X_1 = e^{AT} X_0, 
    \end{equation}
    Substituting (\ref{Z0ePZ0}) into (\ref{align_1}) and (\ref{X1eATX0}) yields
    (\ref{ddmain_result}). Therefore, (\ref{rightproblem}) holds.
    The proof is complete.
\end{proof}

\begin{remark}
    Condition 1) in Theorem \ref{main_result} cannot be verified for given matrix $\Delta$ in general when $A$ is unknown; however, some choices of $\Delta$ are reasonable under the assumption in Problem \ref{P1}. One possible choice is $\Delta=\mu I_n$, because $A\Delta=\Delta A$ holds automatically. Condition 2) ensures that the sampled data to capture enough amount of information on the system. Thus, under these assumptions, the implication in Theorem 1 provides a data-driven necessary condition for the model-based Lyapunov inequality.
\end{remark}

\subsection{Numerical Example}
\begin{figure}[tb]
      \centering
      \includegraphics[width=0.95\columnwidth]{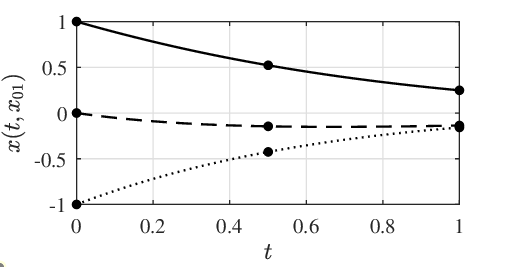}

      \vspace{0.4em}

      \includegraphics[width=0.95\columnwidth]{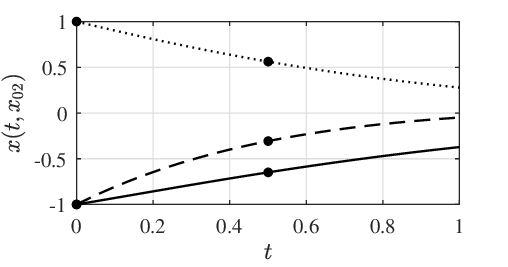}
      
      \caption{Sampled state trajectories used in the numerical example in Section III. The upper and lower panels show the trajectories generated from the initial states $x_{01}$ and $x_{02}$, respectively. The black markers indicate the sampled states.}
      \label{figure_1}
\end{figure}

Let us illustrate Theorem \ref{main_result} through a numerical example.
Consider the system (\ref{auto_sys}) with
\begin{equation}
    A = \begin{bmatrix}
        -1.5 & \hspace{3mm}0.5 & -0.3 \\
        -0.4 & -1.5 & \hspace{3mm}0.2 \\
        \hspace{3mm}0.1 & -0.6 & -1.5
    \end{bmatrix}.
    \nonumber
\end{equation}
Suppose that $A$ is unknown but the state-trajectory data of the system (\ref{auto_sys}) are collected from two trajectories ($q=2$) with initial states
\begin{equation}
\label{numeric_initial_data}
    x_{01} = \begin{bmatrix}
        1 \\ 0 \\ -1
    \end{bmatrix}, x_{02} = \begin{bmatrix}
        -1 \\ -1 \\ 1
    \end{bmatrix},
    N_1 = 2, N_2=1,
\end{equation}
and sampling period $T = 0.5$. The resulting sampled trajectories are shown in  Fig. \ref{figure_1}, and the dataset $\mathcal{D}$ in (\ref{st_dataset}) is expressed as
\begin{equation}
\begin{aligned}
\mathcal{D}={}&
\left\{\rule[-3.2ex]{0pt}{8.5ex}\right.
\left(
1.0,0.0,
\begin{bmatrix}
\hspace{3mm}1.0000\\
\hspace{3mm}0.0000\\
-1.0000
\end{bmatrix}
\right),
\left(
1.0,0.5,
\begin{bmatrix}
\hspace{3mm}0.5219\\
-0.1455\\
-0.4252
\end{bmatrix}
\right),
\\
&
\hspace{4mm} \left(
1.0,1.0,
\begin{bmatrix}
\hspace{3mm}0.2481\\
-0.1367\\
-0.1577
\end{bmatrix}
\right),
\left(
2.0,0.0,
\begin{bmatrix}
-1.0000\\
-1.0000\\
\hspace{3mm}1.0000
\end{bmatrix}
\right),
\\
&
\hspace{4mm} \left(
2.0,0.5,
\begin{bmatrix}
-0.6488\\
-0.3071\\
\hspace{3mm}0.5619
\end{bmatrix}
\right)
\left.\rule[-3.2ex]{0pt}{8.5ex}\right\}.
\end{aligned}
\label{eq:numerical_dataset}
\end{equation}
Moreover, $\Delta = -I_3$ is given. Then, let us construct $F_\mathcal{D}(P)$ satisfying (\ref{rightproblem}) for all $P\in\mathbb{S}^n$ by using Theorem \ref{main_result}. From (\ref{eq:numerical_dataset}), condition 1) is satisfied. Moreover, we can verify condition 2), since the data matrices in (\ref{initial_data_matrix}) and (\ref{final_data_matrix}) are given by
\begin{equation}
    \label{initial_state_data_number}
    X_0 = \begin{bmatrix}
        \hspace{3mm} 1.0000 & \hspace{3mm} 0.5219 & -1.0000 \\
        \hspace{3mm} 0.0000 & -0.1455 & -1.0000 \\
        -1.0000 & -0.4252 & \hspace{3mm} 1.0000
    \end{bmatrix},
    \nonumber
\end{equation}
\begin{equation}
    \label{final_state_data_number}
    X_1 = \begin{bmatrix}
        \hspace{3mm} 0.5219 & \hspace{3mm} 0.2481 & -0.6488 \\
        -0.1455 & -0.1367 & -0.3071 \\
        -0.4252 & -0.1577 & \hspace{3mm} 0.5619
    \end{bmatrix}.
    \nonumber
\end{equation}
Then, by setting $G=I_3$, we obtain the proposition $F_\mathcal{D}(P)$ by
\begin{equation}
    \label{example_inequality}
    e^{-1} X_1^\top P X_1 - X_0^\top P X_0 \prec 0
\end{equation}
from Theorem \ref{main_result}.

We can numerically check the implication (\ref{problem_1}) with $F_\mathcal{D}$ in (\ref{example_inequality}), as follows. Let $P_1=I_3$, which is a solution to (\ref{rightproblem}). Since $P_1$ is also a solution to (\ref{example_inequality}), we can find that (\ref{rightproblem}) is satisfied for $P=P_1$. Similarly, let
$$
P_2 =\begin{bmatrix}
    2 & 0 & 0\\
    0 & 1 & 0\\
    0 & 0 & 1
\end{bmatrix},
$$
which is a solution to (\ref{rightproblem}). Since $P_2$ is also a solution to (\ref{example_inequality}), we can also find that (\ref{rightproblem}) is satisfied for $P=P_2$.

\section{Application to Stability Evaluation}

In this section, we apply Theorem \ref{main_result} to the evaluation of the stability degree of unknown systems.

\subsection{Data-Driven Stability Evaluation}
By combining Lemma \ref{L2} with Theorem \ref{main_result}, we obtain the following corollary, which gives a data-driven lower-bound test for $\alpha (A)$.
\begin{corollary}
    \label{C1}
    Consider system (\ref{auto_sys}), the dataset $\mathcal{D}$ as in (\ref{st_dataset}), and a scalar $\mu \in \mathbb{R}$. Suppose that the condition 2) in Theorem \ref{main_result} and let $G\in \mathbb{R}^{N \times n}$ be matrix such that $X_0G$ is nonsingular. If the inequality
    \begin{equation}
        \label{application_result}
        G^\top (e^{2\mu T}X_1^\top P X_1 - X_0^\top PX_0)G \prec 0
    \end{equation}
    admits no positive definite solution $P \succ 0$, then
    \begin{equation}
    \label{application_theory}
        \alpha(A) \geq -\mu .
    \end{equation}
\end{corollary}

\begin{proof}
    Set $\Delta = \mu I_n$, then condition 1) in Theorem \ref{main_result} is automatically satisfied. By Theorem \ref{main_result}, every positive definite solution $P \succ 0$ of the matrix inequality (\ref{mu_lyap_ineq}) must also satisfy the matrix inequality (\ref{application_result}). Therefore, if the matrix inequality (\ref{application_result}) does not have a positive definite solution, then the matrix inequality (\ref{mu_lyap_ineq}) also admits no positive definite solution. By contraposition of Lemma \ref{L2}, (\ref{application_theory}) is obtained.
\end{proof}

Corollary \ref{C1} provides a feasibility-based lower-bound test for the spectral abscissa using only sampled state-trajectory data. Note that the infeasibility of (\ref{application_result}) is easily detected via LMI solvers since (\ref{application_result}) is a linear matrix inequality. In this way, the stability degree of an unknown continuous-time system can be assessed directly from measured data, without explicit identification of the state matrix.

To compute tighter lower bound, Algorithm \ref{algorithm_1} is useful. Under the assumption in Corollary \ref{C1}, the output of Algorithm \ref{algorithm_1} provides a tight bound estimation.
\begin{algorithm}[t]
    \caption{Data-Driven Stability Evaluation}
    \label{algorithm_1}
    \begin{algorithmic}[1]
        \STATE \textbf{Input:} Data matrices $X_0$, $X_1$, matrix $G$, sampling period $T$, tolerance $\epsilon > 0$, and a finite set $\mathbb{M}=\{\mu_1, \mu_2, \ldots\, \mu_m \} \subseteq \mathbb{R}$.
        \STATE \textbf{Output:} A lower bound of $\alpha(A)$.

        \STATE $\mathbb{M}^* \leftarrow \emptyset$
        
        \FOR{$\mu \in \mathbb{M}$}
        \STATE Solve (\ref{application_result}) with the constraint
        \begin{equation}
            P \succeq \epsilon I_n.
            \nonumber
        \end{equation}
        \IF{the LMI is infeasible}
        \STATE $\mathbb{M}^* \leftarrow \mathbb{M}^* \cup \{\mu\}$
        \ENDIF
        \ENDFOR
        \IF{$\mathbb{M}^* \neq \varnothing$}
        \STATE \textbf{Return:} $\displaystyle \max_{\mu \in \mathbb{M}^*} (-\mu)$
        \ELSE
        \STATE \textbf{Return:} ``Not Found"
        \ENDIF
    \end{algorithmic}
\end{algorithm}

\subsection{Numerical Example for Stability Evaluation}
Let us apply Corollary \ref{C1} to estimate a lower bound of the spectral abscissa $\alpha(A)$ for the system (\ref{auto_sys}). Consider the same system and the dataset in Section III.B. Note that 
\begin{equation}
\label{alpha_result_true}
    \alpha(A) = -1.4178
\end{equation}
since the eigenvalues of $A$ are $-1.6644, -1.4178 +0.6085j$, and $-1.4178-0.6085j$, where $j$ is the imaginary unit. Let $\mu = 2$ and $G=I_3$. Then, since $T=0.5$, the characterized Lyapunov inequality (\ref{application_result}) becomes
\begin{equation}
\label{exact_data_LMI}
  e^2 X_1^\top P X_1 - X_0^\top P X_0 \prec 0 
\end{equation}
For numerical implementation, we construct the LMI, 
\begin{equation}
    \label{ex_twins}
    \left\{
    \begin{array}{l}
       G^\top( e^2 X_1^\top P X_1 - X_0^\top P X_0)G \prec 0, \\
        P \succeq \epsilon I_3.
    \end{array}
    \right.
\end{equation}
with $\epsilon=10^{-6}$. CVX in MATLAB is used to check the feasibility of (\ref{ex_twins}) and the problem is found to be infeasible. Therefore, by Corollary \ref{C1}, we conclude that 
$$
    \alpha(A) \geq -2
$$
This result is consistent with (\ref{alpha_result_true}).

To obtain a tighter estimate, let us use Algorithm \ref{algorithm_1}. More specifically, we consider $$\mathbb{M}=\{2.0000, 1.9999, 1.9998, \ldots, 0\}$$
and check the corresponding LMI feasibility problem for each $\mu \in \mathbb{M}$. The problem remains infeasible for $\mu = 2.0000, 1.9999, ..., 1.4178,$
while it becomes feasible at $\mu = 1.4177$ and we have the positive definite solution
$$
P =\begin{bmatrix}
    \hspace{3mm}0.2935 & -0.0483 & -0.0767 \\
    -0.0483 & \hspace{3mm}0.5177 & -0.1020 \\
    -0.0767 & -0.1020 & \hspace{3mm}0.1888
\end{bmatrix}
$$
for the LMIs in (\ref{ex_twins}). As the result, Algorithm \ref{algorithm_1} outputs $-1.4178$.
Hence, the proposed data-driven test yields the better lower-bound estimate$$\alpha(A) \geq -1.4178.$$ The obtained lower bound is close to the true value in (\ref{alpha_result_true}), which illustrates the effectiveness of the proposed stability-degree evaluation method. 

Additionally, we examined the effect of the sampling period on Algorithm \ref{algorithm_1}. We use the dataset corresponds to the previous example (i.e, (\ref{st_dataset}) with $q=2$ and (\ref{numeric_initial_data})) but the sampling period is $T=0.75$ or $T=1$. For several different choices of $T$, the algorithm \ref{algorithm_1} outputs $-1.4178$ for the both two cases, suggesting that the proposed evaluation method is not overly sensitive to the sampling period in this example.

\section{CONCLUSIONS}

This paper developed a data-based characterization of Lyapunov inequality. In particular, we provided a necessary condition for the model-based Lyapunov inequality directly in terms of measured sampled states. The resulting condition is expressed as a linear matrix inequality constructed only by the dataset and is handled by standard LMI solvers as well as model-based Lyapunov inequality. As an application, we used this characterization to obtain a feasibility-based lower-bound test for the stability degree of continuous-time unknown systems. The numerical example showed that the proposed method can produce a tight estimate of the spectral abscissa from sampled trajectory data.

Future work will focus on robustness to noisy measurements, systematic and data-efficient choices of $G$, and extensions to controlled, time-varying, and nonlinear continuous-time systems. 

It is numerically shown that $F_\mathcal{D}$ in (\ref{ddmain_result}) is not always equivalent to the original Lyapunov inequality in (\ref{delta_lyap_ineq}). This gap raises a fundamental question of whether Problem \ref{P1} is solvable or not. While this question can be addressed within the framework of data informativity~\cite{c24}, it remains open.
\section*{Acknowledgements} 

ChatGPT is used to assist with language editing, including improvements to grammar, clarity, readability, and academic style. The authors take responsibility for all the contents of the paper.

\end{document}